\documentclass[%
reprint,
superscriptaddress,
 amsmath,
 amssymb,
 aps,
 prd,
floatfix,
]{revtex4-2}

\usepackage{graphicx}
\usepackage{wrapfig, tikz, amsmath, amssymb}
\usepackage{dcolumn}
\usepackage{capt-of}
\usepackage{capt-of}
\usepackage[normalem]{ulem}
\usepackage{lineno}
\usepackage{multirow}
\usepackage{lineno}
\usepackage{booktabs}
\usepackage{placeins}
\usepackage{bm}
\usepackage{hyperref}
\hypersetup{
     colorlinks=true,
     linkcolor=blue,
     filecolor=magenta,
     urlcolor=blue,
     citecolor=blue,
     }
\usepackage[T1]{fontenc}            

\begin{document}
\preprint{APS/123-QED}


\title {Evaluation of Post-LHC Hadronic Interaction Models Using Muon Multiplicity in EAS Measured with the GRAPES-3 Experiment}


\author   {C.R.~Raveena}     \affiliation{Amity University, Uttar Pradesh, Noida, 201301, India}
\author   {B.~Parida}
\email{bparida@amity.edu}
\affiliation{Amity University, Uttar Pradesh, Noida, 201301, India}
\author   {P.K.~Mohanty}  
\email{pkm@tifr.res.in}
\affiliation{Tata Institute of Fundamental Research, Homi Bhabha Road, Mumbai 400005, India}
\author   {F.~Varsi}         \affiliation{Karlsruhe Institute of Technology, Institute of Experimental Particle Physics, D-76021 Karlsruhe, Germany}
\author   {M.~Chakraborty}   \affiliation{IRFU, CEA, Université Paris-Saclay, Bât 141, 91191 Gif-sur-Yvette, France}
\author   {S.R.~Dugad}       \affiliation{Tata Institute of Fundamental Research, Homi Bhabha Road, Mumbai 400005, India}
\author   {S.K.~Gupta}       \affiliation{Tata Institute of Fundamental Research, Homi Bhabha Road, Mumbai 400005, India}
\author   {U.D.~Goswami}     \affiliation{Dibrugarh University, Dibrugarh 786004, India}
\author   {B.~Hariharan}     \affiliation{Tata Institute of Fundamental Research, Homi Bhabha Road, Mumbai 400005, India}
\author   {Y.~Hayashi}        \affiliation{Graduate School of Science, Osaka Metropolitan University, Sugimoto, Sumiyoshi, Osaka 558-8585, Japan}
\author   {P.~Jagadeesan}    \affiliation{Tata Institute of Fundamental Research, Homi Bhabha Road, Mumbai 400005, India}
\author   {A.~Jain}          \affiliation{Tata Institute of Fundamental Research, Homi Bhabha Road, Mumbai 400005, India}
\author   {P.~Jain}          \affiliation{Indian Institute of Technology Kanpur, Kanpur 208016, India}
\author   {M.~Karthik}       \affiliation{Tata Institute of Fundamental Research, Homi Bhabha Road, Mumbai 400005, India}
\author   {R.~Kataria}       \affiliation{Birla Institute of Technology \& Science Pilani, Hyderabad Campus, Jawahar Nagar, Kapra Mandal, Telangana – 500078, India}
\author   {S.~Kawakami}      \affiliation{Graduate School of Science, Osaka Metropolitan University, Sugimoto, Sumiyoshi, Osaka 558-8585, Japan}
\author   {A.K.~Nayak}       \affiliation{Institute of Physics, Sachivalaya Marg, Bhubaneswar 751005, India}
\author   {P.K.~Nayak}         \affiliation{Tata Institute of Fundamental Research, Homi Bhabha Road, Mumbai 400005, India}
\author   {T.~Nonaka}         \affiliation{Institute for Cosmic Ray Research, University of Tokyo, Kashiwa, Chiba 277-8582, Japan}
\author   {R.~Nigam}          \affiliation{Birla Institute of Technology \& Science Pilani, Hyderabad Campus, Jawahar Nagar, Kapra Mandal, Telangana – 500078, India}
\author   {A.~Oshima}         \affiliation{College of Engineering, Chubu University, Kasugai, Aichi 487-8501, Japan}
\author   {D.~Pattanaik}      \affiliation{Gran Sasso Science Institute, I-67100 L’Aquila, Italy, and, INFN - Laboratori Nazionali del Gran Sasso, I-67100 Assergi, L’Aquila, Italy }
\author   {S.~Rout}           \affiliation{Institute of Physics, Sachivalaya Marg, Bhubaneswar 751005, India}
\author   {R.~Sahoo}          \affiliation{Indian Institute of Technology Indore, Indore 453552, India}
\author   {S.~Sarkar}         \affiliation{Tata Institute of Fundamental Research, Homi Bhabha Road, Mumbai 400005, India}
\author   {R.~Scaria}         \affiliation{École Polytechnique Fédérale de Lausanne, Rte Cantonale, 1015 Lausanne, Switzerland}
\author   {M.~Talwar}         \affiliation{Tata Institute of Fundamental Research, Homi Bhabha Road, Mumbai 400005, India}

\collaboration{GRAPES-3 Collaboration} \noaffiliation


\begin{abstract}

The interpretation of extensive air shower (EAS) observables is strongly dependent on hadronic interaction models, which describe the interactions of primary cosmic rays with atmospheric nuclei. These models have been continuously tuned over the past decades through theoretical developments and constraints from increasingly precise collider measurements, particularly from the Large Hadron Collider (LHC). The muon component of EAS is a sensitive observable for testing hadronic interaction models, whose predictions influence the interpretation of cosmic ray composition measurements, $\gamma$-hadron separation, and atmospheric muon studies.  The GRAPES-3 experiment measures the muon component of EAS using a 560 m$^2$ area muon telescope. We investigate the muon multiplcity predictions of the latest post-LHC hadronic interaction models, SIBYLL 2.3e,  QGSJET III-01, and EPOS LHC-R, implemented in CORSIKA v:7.8010 in the energy range of 100 TeV - 1 PeV, and test them against the data from the GRAPES-3 experiment. By using mono-energetic vertical showers, differences between these models with their predecessors are examined first, followed by a comparison among themselves. EAS simulated with a differential spectral index of -1 in the primary energy range of 10 TeV–10 PeV are combined according to the Global Spline Fit (GSF) CR composition model and compared with GRAPES-3 data.  All three hadronic interaction models predict a mean muon multiplicity higher than the observed data. SIBYLL 2.3e and QGSJET III-01 show a closer agreement with the data (with deviations within 5\% and 7\%, respectively), while EPOS LHC-R exhibits a larger deviation (within 18\%), demonstrating that the predicted muon content depends significantly on the choice of hadronic interaction model.

\end{abstract}

\maketitle

\section{Introduction}

Cosmic rays (CRs) are highly energetic charged particles that arrive from outer space, covering energies from  $10^9$ eV up to $10^{20}$~eV. Understanding their origin, acceleration and propagation requires precise knowledge of their energy spectrum and mass composition across a wide range of energies \cite{gaisser2016,Blasi2013}. Although satellite and balloon-borne experiments provide detailed measurements at lower energies, the flux of  CRs above $100\,\mathrm{TeV}$ becomes low for statistically significant detection, making ground-based air-shower experiments essential in this regime~\cite{Kampert2012}. When a high-energy  CR interacts with the atmosphere of the Earth, it initiates a cascade of secondary particles called an   extensive air shower (EAS) \cite{Matthews2005}. The muon content is one of the important observables in an EAS that is sensitive to the composition of primary CRs (PCRs) \cite{Cobos:2020nut}. Muons are produced predominantly from the decay of charged pions and kaons in the hadronic cascades. They retain information on the hadronic interactions of the EAS, where a significant fraction of the interaction energies and phase space, particularly the forward region, are not directly accessible to accelerator experiments~\cite{UlrichPhysRevD.83.054026}. Thus, phenomenological hadronic interaction models are required to extrapolate collider measurements such as the Large Hadron Collider (LHC), to these energies inaccessible phase space regions. 
 
The development of an EAS is determined by the properties of the  PCRs, particularly its energy and mass, and by the hadronic interactions that govern particle production in the atmosphere. In particular, heavier primaries tend to interact higher in the atmosphere and produce  EASs with more muons compared to lighter primaries of the same energy. As a result, observables such as muon content, maximum shower depth \cite{AugerPhysRevD.90.122005}, etc., are widely used to infer the mass composition of PCRs. However, the interpretation of these observables is inherently model-dependent, as they rely on the underlying description of hadronic interactions \cite{Engel2011}. 
Therefore, detailed Monte Carlo (MC) simulations are required to establish the connection between measured  EAS observables and the properties of the PCRs.

The importance of accurate hadronic interaction modeling has been highlighted by several experimental observations. Measurements by the 
various indirect experiments have reported discrepancies between the observed and simulated muon content of the EASs, with simulations generally predicting fewer muons than measured in the data \cite{PierreAuger:2021zny,Apel2017}. This long-standing discrepancy, commonly referred to as the muon puzzle \cite{Albrecht2022}, indicates possible shortcomings in the current description of hadronic particle production at ultra-high energies and motivates further validation of hadronic interaction models using experimental measurements. Recent efforts have focused on global tuning of hadronic interaction models using both accelerator and astroparticle measurements, highlighting the importance of experimental constraints of  EAS observables in improving model predictions \cite{Albrecht2026}.

Indirect experiments extensively perform  EAS simulations to determine the expected detector response to  EASs. Simulation frameworks such as CORSIKA \cite{Heck:1998vt}, AIRES \cite{Sciutto:1999jh} and CONEX \cite{conex} are widely used to model the development of  EASs in the atmosphere. Over the past few decades, hadronic interaction models used in EAS simulations have evolved considerably, incorporating advancements in theoretical descriptions together with high-precision measurements from accelerator experiments. Earlier generations of models, such as QGSJET 01 \cite{KALMYKOV199717}, SIBYLL 2.1 \cite{Ahn:2009wx}, and EPOS 1.99 \cite{Pierog:2009zt}, were developed without constraints from LHC measurements and are commonly referred to as pre-LHC models. With the availability of LHC data, hadronic interaction models were tuned to collider measurements, giving rise to post-LHC models, namely QGSJET II-04 \cite{Ostapchenko:2010vb}, SIBYLL 2.3d \cite{sibyll2.3d} and EPOS-LHC \cite{Pierog:2013ria}. However, continued progress in both accelerator measurements and the theoretical understanding of hadronic interactions has motivated further development of hadronic interaction models. These efforts have resulted in the latest generation of models implemented in CORSIKA v:7.8010 \cite{corsika78010}  (from April, 2025), namely QGSJET III-01 \cite{qgsjetiii}, SIBYLL 2.3e \cite{sibyll2.3d}, and EPOS LHC-R \cite{eposlhcr}, which incorporate updated descriptions of hadronic particle production  maintaining consistency with available collider measurements. Investigating how these developments influence  EAS observables, particularly the muon component, is therefore essential for reducing model-dependent uncertainties in CR composition, gamma ray astronomy, atmospheric muon studies, etc.

In this paper, we investigate the performance of the latest hadronic interaction models available in CORSIKA v:7.8010 by comparing the muon multiplicity  measured by the GRAPES-3 experiment. The study focuses on the latest three models, namely QGSJET III-01, SIBYLL 2.3e, and EPOS LHC-R, which differ in their treatment of high-energy hadronic interactions and predict different muon numbers in EASs. We first examine the impact of recent updates in the models by comparing the muon multiplicities predicted by the latest versions with those obtained from their predecessor models. We then quantify the intrinsic differences among the three latest models using mono-energetic vertical  EAS simulations for   PCRs  with different energies. Finally, the model predictions are compared with experimental muon multiplicity distributions (MMDs) measured by GRAPES-3 to assess their ability to reproduce the observed muon content and to evaluate the associated model-dependent uncertainties relevant to CR composition studies.

This paper is organized as follows. Section~\ref{grapes3} introduces the GRAPES-3 experiment and Section~\ref{datasets} outlines the experimental and simulated datasets used for this analysis. Section~\ref{compare_monoE} presents a comparison of muon multiplicity between the latest hadronic interaction models and their earlier versions using mono-energetic  EASs, and also the comparison among the latest models. In Section~\ref{compare_datamc}, the model predictions of $N_\mu$ are compared with the GRAPES-3 measurements. Finally, the main results and conclusions are summarized in Section~\ref{summary}.

\section{The GRAPES-3 Experiment}
\label{grapes3}

The GRAPES-3 experiment (Gamma Ray Astronomy at PeV EnergieS -- phase 3) \cite{grapes32005}, located at Ooty, Tamil Nadu, India (11.4\textdegree N, 76.7\textdegree E; 2200 m above sea level), is a ground-based EAS   experiment designed to study PCRs  from a few TeV to beyond 10 PeV. The GRAPES-3 experimental setup comprises two detector systems: a scintillator detector array and a muon telescope. It is designed for precise measurements of the CR energy spectrum, composition, gamma ray astronomy, and various solar and atmospheric phenomena. The GRAPES-3  scintillator array is designed as one of the most compact conventional  EAS arrays, with adjacent detectors separated by only 8~m and arranged in a hexagonal symmetric geometry \cite{GRAPES-3:2009hmc}. It provides overlap with direct measurements and enables the precise determination of the mass composition and energy spectrum. Recently, the collaboration reported measurement of the CR proton spectrum in the energy range of 50 TeV to 1.3 PeV with evidence of a spectral hardening at $\sim$165 TeV, demonstrating the capability of the experiment to perform precision measurements in the TeV - PeV energy region \cite{FahimPRL}. 

\begin{figure}[t]
    \centering
    \includegraphics[width=1\linewidth]{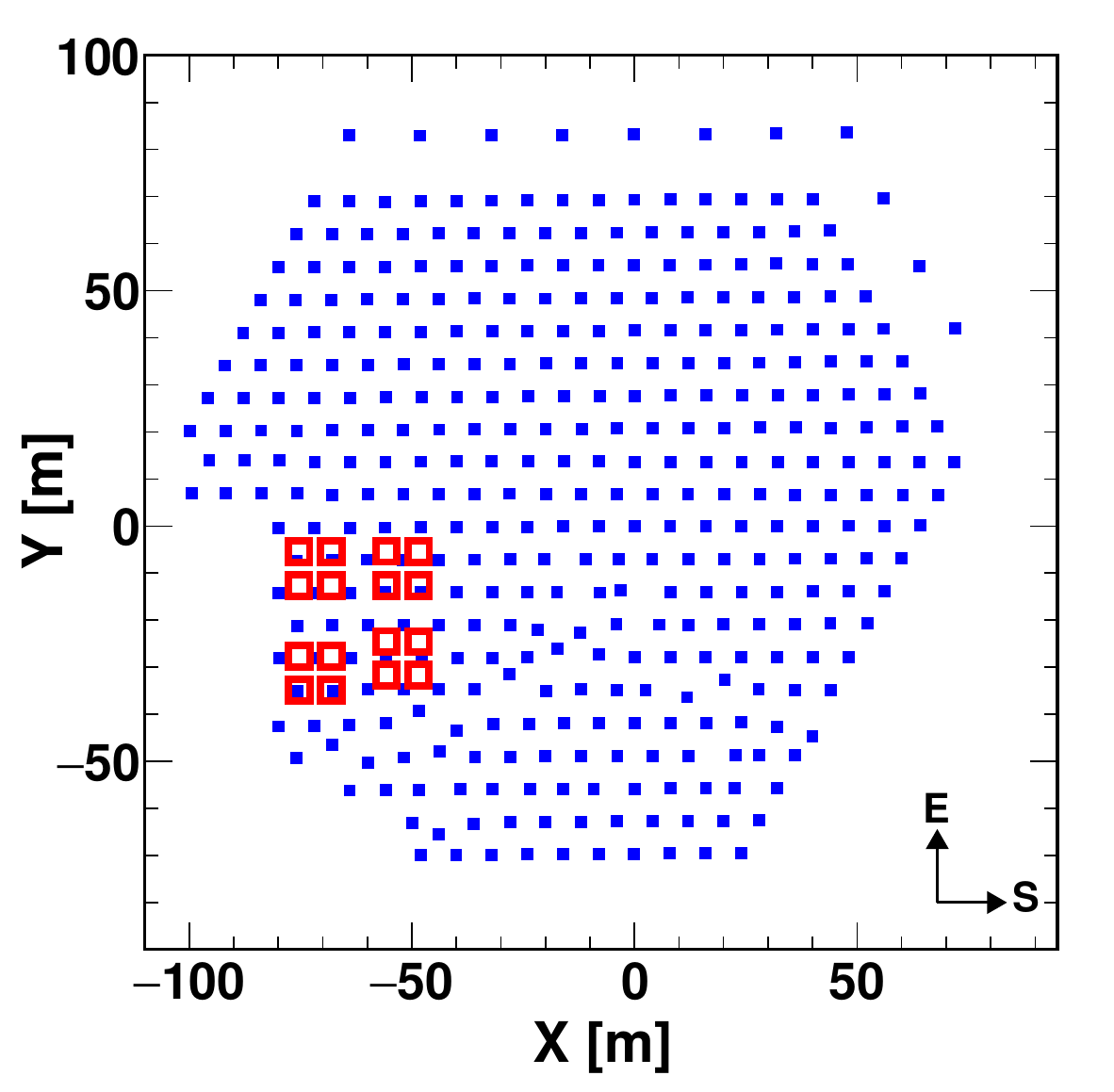}
    \caption{Schematic of GRAPES-3 detectors displaying SDs (\textcolor{blue}{$\blacksquare$}) and G3MT modules (\textcolor{red}{$\square$}).}
    \label{g3array}
\end{figure}

A schematic of the GRAPES-3 experimental setup is shown in Fig.~\ref{g3array}. It consists of $\sim$400 plastic scintillator detectors (SDs) (1 m$^{2}$ each) spread over 25,000 m$^{2}$, optimized to detect the electromagnetic component of EAS \cite{Hayashi2005}. 
Each detector records both particle density and arrival time information, which are used to reconstruct the location of the shower core, shower size, and arrival direction.

The muon component of the EAS is measured by the GRAPES-3 Muon Telescope (G3MT), which consists of 16 modules with a total active area of 560~m$^2$ \cite{Hayashi2005}. Each module has an area of 35~m$^2$ and contains 232 proportional counters (PRCs), resulting in a total of 3712 PRCs. The PRCs are made from galvanized mild-steel tubes of length 6~m and cross-sectional area $10~\mathrm{cm}\times10~\mathrm{cm}$, with a wall thickness of 2.3~mm. Within each module, the counters are arranged in four layers, with successive layers oriented orthogonally to provide two-dimensional tracking information. The adjacent layers are separated by 15~cm thick concrete slabs, while an absorber corresponding to approximately $550~\mathrm{g\,cm^{-2}}$ is placed above the detector. This absorber suppresses the electromagnetic and hadronic components of the  EAS and provides a threshold energy of  $\sec\theta_\mu$~GeV for muons incident at a zenith angle $\theta_\mu$ \cite{Hayashi2005}.

\section{DATASETS}
\label{datasets}

\subsection{Experimental Dataset}
\label{dataset_grapes3}

For this analysis, GRAPES-3 data for 2014 with a live time of 300 days were used. Both experimental and simulated data are reconstructed using the GRAPES-3 data analysis framework to estimate the physical properties of the EASs of the secondary particles recorded by the array. The SDs as shown in Fig. \ref{g3array} record the arrival time ($t$) and the density ($\rho$) of the charged particles. The EAS parameters, such as shower size ($N_e$), shower age ($s$), and core location ($ X_c , Y_c$), are reconstructed by fitting the Nishimura-Kamata-Greisen (NKG) function \cite{Kamata:1958xka, Greisen:1960wc} to the observed particle densities, while timing information ($t$) is used to determine the direction of arrival ($\theta$, $\phi$) \cite{Tanaka_2012}.  G3MT samples the muonic component in the EASs by counting the reconstructed muon tracks based on the PRC hit information (The details of the muon track reconstruction procedure are described in Ref. ~\cite{Varsi:2023rce}). The reconstructed EAS parameters, combined with the corresponding muon track data, are used in this analysis. 

 A common set of selection criteria is applied to both data and simulated  events mentioned in Section \ref{powelaw_showers} to ensure a consistent and unbiased comparison. Reconstructed  EAS events were selected within the zenith angle $0^\circ \leq \theta \leq 25^\circ$ to reduce the systematic uncertainties caused by inclined events. The parameter $s$ is confined within the range $0.02 \leq s \leq 1.98$ to exclude poorly reconstructed events due to the s parameter converging to its limits (0, 2).
A fiducial area cut of 50~m radius from the center of the array is applied on the EAS cores to limit the contamination of the mis-reconstructed EAS due to the landing of the core outside the array to less than 1\%. In addition, EAS cores were considered beyond the 60~m radius from the center of the G3MT, to minimize the contribution of hadrons to less than 2\% \cite{Varsi:2023rce}. In addition, events that had $N_e > 10^4$ were considered, corresponding to a trigger efficiency greater than 90\% \cite{FahimPRL}. After applying the event selection criteria described above, the final dataset comprising $6.9 \times 10^7$ events is used for comparison with the MC simulation data.

\subsection{Simulated Dataset}
EAS simulations are  generated for five primaries: proton (H), helium (He), nitrogen (N), aluminum (Al) and iron (Fe). Hadronic interactions below 80 GeV are treated with the low energy hadronic interaction model  FLUKA 2024.1 \cite{battistoni2015fluka, Ferrari2005}. Hadrons and muons are simulated to energies of 50 MeV and 10 MeV, respectively, while electrons/positrons and photons are tracked down to 1 MeV to reach the GRAPES-3 observational level of 2.2 km a.s.l. Two different types of  EAS samples were generated that satisfied the conditions aforementioned.

\subsubsection{Mono-energetic EAS Simulations}
\label{mono-E-dataset}

In this sample, two mono-energetic vertical ($\theta = 0^\circ$) EAS datasets are generated. The first dataset, denoted as Dataset I, is generated using CORSIKA v:7.7550~\cite{corsika7550}  (from April, 2024) with high energy hadronic interaction models QGSJET II-04, SIBYLL 2.3d , and EPOS-LHC  coupled with FLUKA low energy model for all considered primaries. Here, a total of 5 $\times 10^{3}$ EASs  are simulated at fixed primary energies of 100 TeV and 1 PeV. The second dataset, denoted as Dataset II, is generated for all primaries using CORSIKA v:7.8010 with the  high energy hadronic interaction models QGSJET III-01, SIBYLL 2.3e and EPOS LHC-R, but with the same low energy model FLUKA. In this dataset a total of $10^{4}$ EASs are generated at primary energies of 100 TeV, 159 TeV, 251 TeV, 398 TeV, 631 TeV and 1 PeV, corresponding to logarithmically spaced intervals in the range $\log_{10}(E/\mathrm{TeV}) = 2$--$3$.

\subsubsection{Power-law Distributed EAS Simulations}
\label{powelaw_showers}

EASs were generated using CORSIKA v:7.8010, with high energy hadronic interaction models QGSJET III-01, SIBYLL 2.3e and EPOS LHC-R. The primary energies were sampled according to a differential energy spectrum with a spectral index of $-1$ in the energy ranges of 10 TeV--1 PeV and 1--10 PeV, to obtain uniform and sufficient statistics in all energy bins. This choice is made because, for a conventional CR spectrum with a spectral index of $-2.7$, increasing the energy by a factor of 10 would reduce the number of events by a factor of $\sim$50, resulting in insufficient statistics at higher energies. A total of $10^5$ and $2.5 \times 10^4$   were generated in these respective energy intervals.   The zenith angle $\theta$ is sampled uniformly between $0^\circ$ and $25^\circ$, while the azimuthal angle $\phi$ is sampled uniformly between $0^\circ$ and $360^\circ$. Each  EAS is resampled 50 times in a circular area of 150 m uniformly from the center of the array to increase the statistics. To compare with GRAPES-3 experimental data using real CR flux models, these simulations were further weighted according to different CR composition models. Details of this reweighting procedure are described in Section \ref{compare_datamc}.\\

\section{Analysis \& Results}
\subsection{Inter-comparison of hadronic interaction models}
\label{compare_monoE}

 EAS development is governed by hadronic interactions at energies and phase spaces well beyond the reach of collider experiments. As a result, the choice of hadronic interaction model directly affects the interpretation of CR measurements. Recent updates to these models have modified the particle production mechanisms and changed the predicted muon content of  EASs. Since the number of muons ($N_\mu$) is one of the key observables used in CR composition studies, such variations represent an important source of systematic uncertainty in the interpretation of experimental data.

In this section, we investigate the predictions $N_\mu$ at the GRAPES-3 observational level using the considered hadronic interaction models using mono-energetic vertical  EASs, without the application of detector response, trigger effects, and shower reconstruction. Therefore, the resulting differences predominantly reflect the underlying treatment of hadronic interactions and particle production within each model. We first examine how the updates in each hadronic interaction model affect the predictions $N_\mu$ relative to their older versions, and then compare these across the latest versions of the different models. In this analysis, muons with \(E_{\mu} \geq 1\) GeV were considered, corresponding to the threshold energy for vertically incident muons in the G3MT. 

\begin{figure}[h!]
    \centering
    \includegraphics[width=\linewidth]{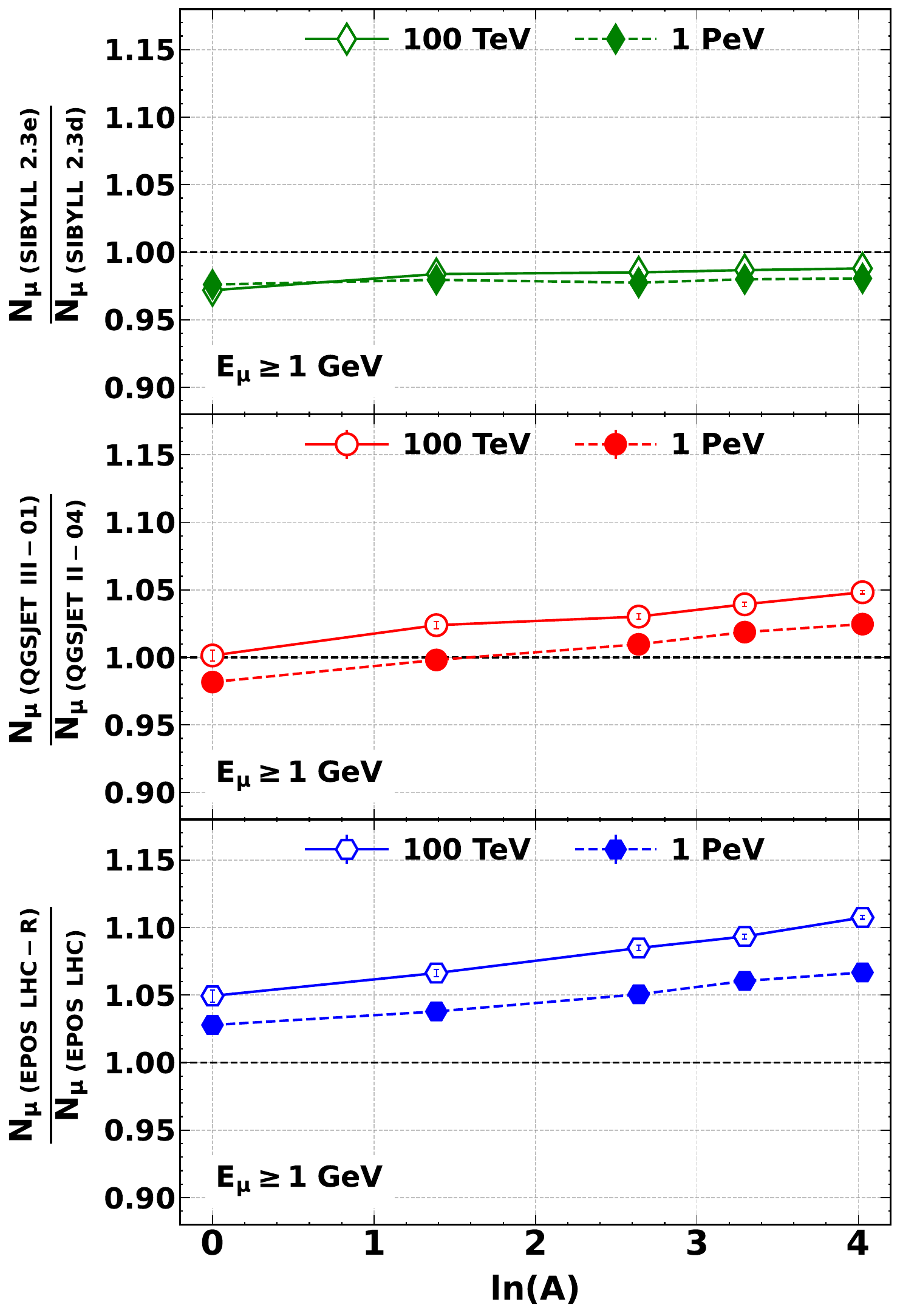}
    \caption{Ratio of the $\langle N_\mu \rangle$predicted by the latest hadronic interaction models to that predicted by the older versions, shown for primaries H, He, N, Al, and Fe at 100 TeV (open markers) and 1 PeV (solid markers).}
    \label{fig:percent_diff_old_vs_new}
\end{figure}

\begin{table*}[t]
\centering
\caption{Comparison of the $\langle N_\mu \rangle$predicted for different primary
particles by the updated and older versions of SIBYLL, QGSJET, and EPOS
at 100 TeV and 1 PeV. The ratio represents the $\langle N_\mu \rangle$
predicted by the updated version relative to the older version.
The uncertainties in the ratios are obtained by propagating the
statistical uncertainties of the corresponding $\langle N_\mu \rangle$.}
\scriptsize
\setlength{\tabcolsep}{3pt}
\renewcommand{\arraystretch}{1.4}

\begin{tabular}{c|c|ccc|ccc|ccc}
\hline
\hline
& & \multicolumn{3}{c|}{SIBYLL}
& \multicolumn{3}{c|}{QGSJET}
& \multicolumn{3}{c}{EPOS} \\

\cline{3-5}
\cline{6-8}
\cline{9-11}

Energy & Primary
& 2.3e & 2.3d & 2.3e/2.3d
& III-01 & II-04 & III-01/II-04
& LHC-R & LHC & LHC-R/LHC \\

\hline

\multirow{5}{*}{100 TeV}
& H
& $1179\pm3$ & $1213\pm4$ & $0.9720\pm0.0040$
& $1215\pm3$ & $1213\pm4$ & $1.0016\pm0.0041$
& $1282\pm3$ & $1222\pm4$ & $1.0491\pm0.0042$ \\

& He
& $1353\pm2$ & $1375\pm3$ & $0.9840\pm0.0026$
& $1416\pm2$ & $1383\pm3$ & $1.0239\pm0.0027$
& $1475\pm2$ & $1383\pm3$ & $1.0665\pm0.0027$ \\

& N
& $1535\pm2$ & $1559\pm3$ & $0.9846\pm0.0023$
& $1636\pm2$ & $1588\pm3$ & $1.0302\pm0.0023$
& $1683\pm2$ & $1551\pm2$ & $1.0851\pm0.0019$ \\

& Al
& $1662\pm2$ & $1684\pm2$ & $0.9869\pm0.0017$
& $1800\pm2$ & $1731\pm2$ & $1.0399\pm0.0017$
& $1824\pm2$ & $1669\pm2$ & $1.0929\pm0.0018$ \\

& Fe
& $1843\pm1$ & $1865\pm2$ & $0.9882\pm0.0012$
& $2038\pm1$ & $1944\pm2$ & $1.0484\pm0.0012$
& $2039\pm1$ & $1841\pm2$ & $1.1076\pm0.0013$ \\

\hline

\multirow{5}{*}{1 PeV}
& H
& $9466\pm20$ & $9698\pm28$ & $0.9761\pm0.0035$
& $9398\pm18$ & $9573\pm26$ & $0.9817\pm0.0033$
& $10193\pm20$ & $9917\pm30$ & $1.0278\pm0.0037$ \\

& He
& $10852\pm13$ & $11078\pm19$ & $0.9796\pm0.0020$
& $11014\pm12$ & $11035\pm18$ & $0.9981\pm0.0020$
& $11740\pm14$ & $11312\pm19$ & $1.0378\pm0.0021$ \\

& N
& $12208\pm10$ & $12490\pm16$ & $0.9774\pm0.0015$
& $12620\pm10$ & $12499\pm15$ & $1.0097\pm0.0015$
& $13302\pm10$ & $12662\pm15$ & $1.0505\pm0.0015$ \\

& Al
& $13003\pm10$ & $13269\pm14$ & $0.9800\pm0.0013$
& $13565\pm9$ & $13315\pm14$ & $1.0188\pm0.0013$
& $14179\pm10$ & $13371\pm13$ & $1.0604\pm0.0013$ \\

& Fe
& $13945\pm9$ & $14222\pm13$ & $0.9805\pm0.0011$
& $14700\pm8$ & $14347\pm13$ & $1.0246\pm0.0011$
& $15214\pm9$ & $14263\pm12$ & $1.0667\pm0.0011$ \\

\hline
\hline
\end{tabular}

\label{table-oldvsnew}
\end{table*}
Although the hadronic interaction models used in the EAS simulations are based on similar theoretical frameworks, they differ in the level of detail with which these processes are implemented \cite{Engel2011}. These differences, along with updates in model implementations, can affect the predicted $N_\mu$. In this section, we present a comparison of $N_\mu$ predictions with QGSJET III-01, SIBYLL~2.3e, and EPOS LHC-R with their earlier versions, QGSJET II-04, SIBYLL~2.3d, and EPOS LHC, respectively.

SIBYLL~2.3e is an updated version of SIBYLL~2.3d that corrects an inconsistency in the angular distribution of secondary particles produced in hadronic interactions. This correction improves the internal consistency of the model without significantly altering particle production, and no major differences in  EAS observables are expected between the two versions.

QGSJET III-01  is a recent update of the QGSJET II-04 model, which introduces an improved treatment of the interaction between produced particles and soft gluons, replacing the simplified treatment used in earlier versions \cite{OSTAPCHENKO2024103004} and  \cite{Ostapchenko:2024myl}. The predicted $X_{\mathrm{max}}$ that represents the atmospheric depth of the shower maximum position  is increased by approximately 15 g.cm$^{-2}$, while no significant change in $N_{\mu}$ is expected \cite{qgsjetiii}.

EPOS LHC-R~\cite{Pierog:2023ahq} introduces an updated core--corona approach that leads to earlier formation of the core region and modifies secondary particle production relative to EPOS LHC. The model predicts a slightly lower proton--air cross section, together with higher elasticity and multiplicity, resulting in deeper air shower development. The  $X_{\mathrm{max}}$ in EPOS LHC-R is approximately 25~g\,cm$^{-2}$ deeper than in EPOS-LHC~\cite{eposlhcr}. Modifications to the fragmentation process, including isospin effects in $\rho$-meson production, increase the predicted muon content by approximately 10\% compared to EPOS-LHC~\cite{eposlhcr}.

To assess the impact of the updated hadronic interaction models, we compare the mean number of muons $\langle N_\mu \rangle$, predicted by the older and updated model versions for the H, He, N, Al and Fe primaries at 100~TeV and 1~PeV. Dataset I and II mentioned in Section \ref{mono-E-dataset} used for this analysis, containing $5 \times 10^3$ events for the predecessor versions and $10^4$ events for the updated versions. Fig.~\ref{fig:percent_diff_old_vs_new} shows the ratio of $\langle N_\mu \rangle$  predicted by each updated model to that predicted by its corresponding older version. These comparisons quantify the changes in the predicted muon multiplicity resulting from the model updates and examine their dependence on primary mass and energy.

SIBYLL 2.3e predicts muon multiplicities lower than those of SIBYLL 2.3d for all primaries at both energies, with deviations generally below 3\%. This is consistent with the fact that SIBYLL 2.3e primarily incorporates minimal corrections only, without introducing substantial changes to the overall particle production characteristics. 

The QGSJET III-01 model predicts muon multiplicities higher than those of QGSJET II-04 for heavier primaries.  At 100 TeV, the enhancement gradually increases from approximately 0.1\% for proton primaries to nearly 5\% for iron primaries. At 1 PeV, QGSJET III-01 predicts about 1.8\% fewer muons for proton primaries, while the difference increases to approximately 2.5\% more muons for iron primaries. This behavior indicates that the modifications introduced in QGSJET III-01 have a moderate impact on muon production, with the effect becoming more pronounced for heavier primaries. 

In contrast, EPOS LHC-R predicts relatively higher muon multiplicity compared to EPOS LHC. The enhancement ranges from approximately 5\% for proton primaries to more than 10\% for iron primaries at 100 TeV, while remaining between approximately 2\% and 7\% at 1 PeV. The stronger dependence on primary mass reflects the modifications in particle production and fragmentation implemented in EPOS LHC-R, which lead to an increased muon production in EAS.

Table~\ref{table-oldvsnew} summarizes the $\langle N_\mu \rangle$ predicted by different hadronic interaction models for different primaries at 100 TeV and 1 PeV.  The relative differences of $N_\mu$ are the smallest for SIBYLL, remain moderate for QGSJET, and are the largest for EPOS. Furthermore, the difference  increases with primary mass, indicating that modifications in hadronic interaction models have a stronger impact on  EASs initiated by heavier nuclei.  Since muon multiplicity is a key composition-sensitive observable, even differences of a few percent can influence the interpretation of experimental data and the inferred primary composition. 

\noindent
\includegraphics[width=0.9\columnwidth]{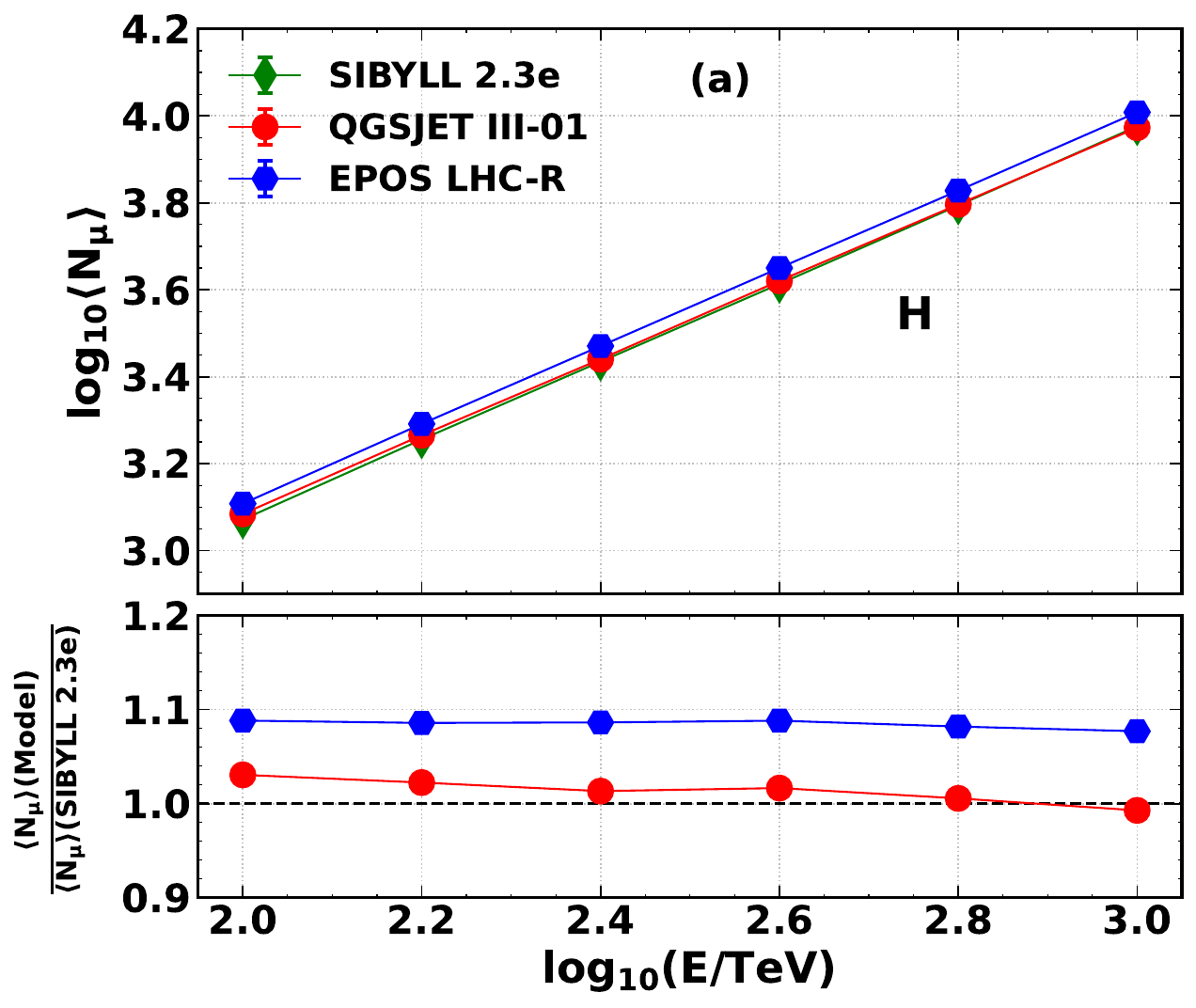}

\includegraphics[width=0.9\columnwidth]{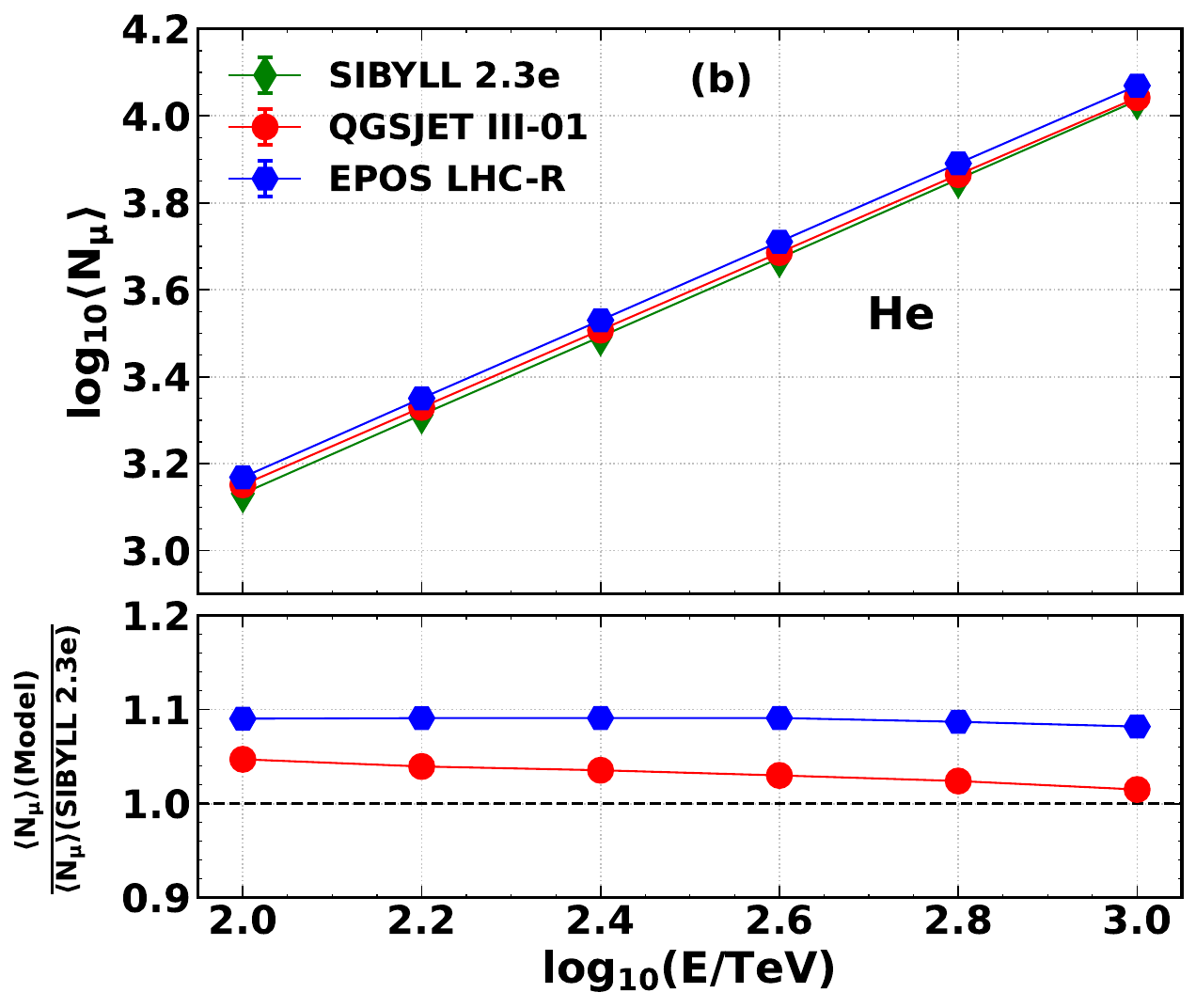}

\includegraphics[width=0.9\columnwidth]{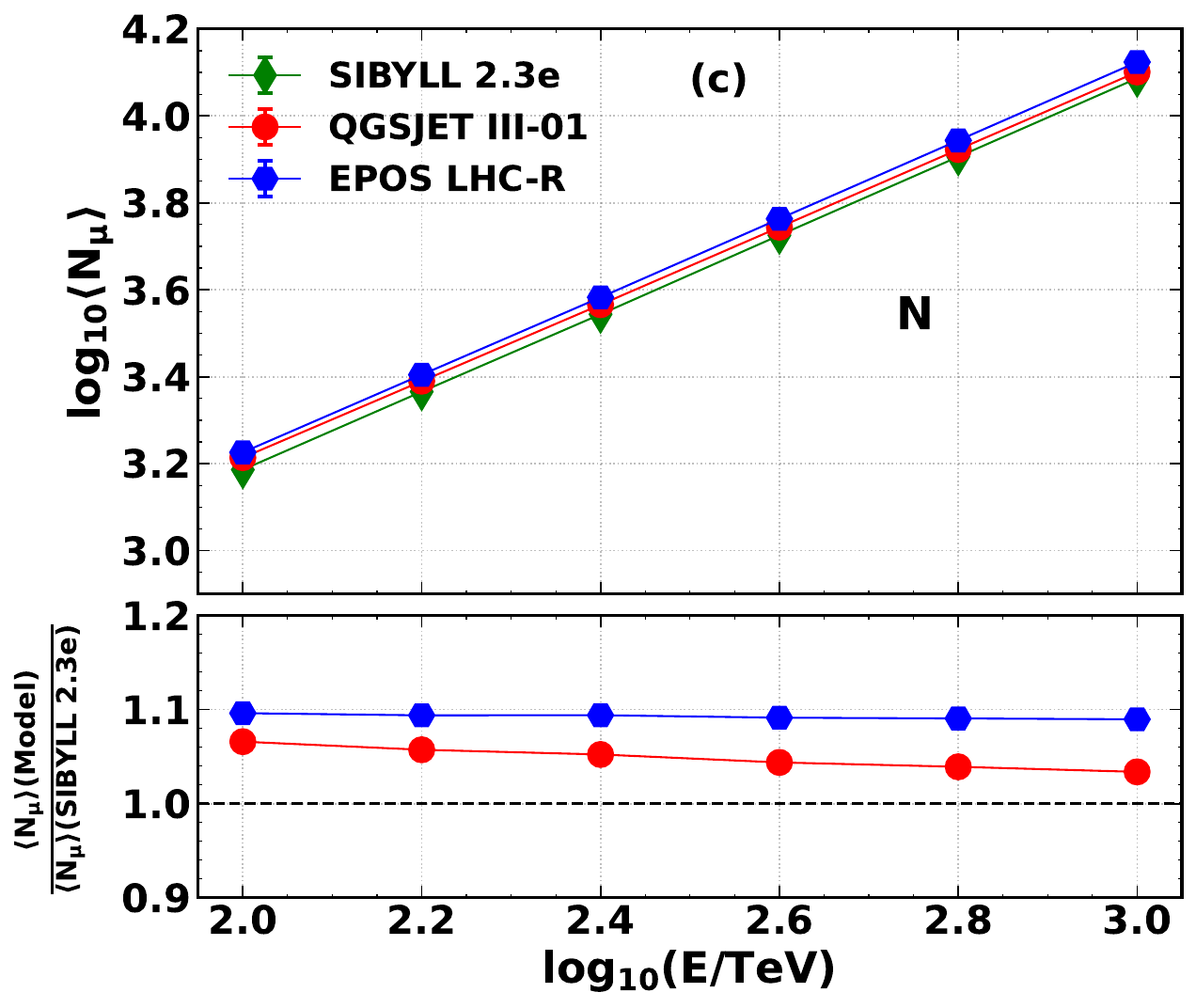}

\includegraphics[width=0.9\columnwidth]{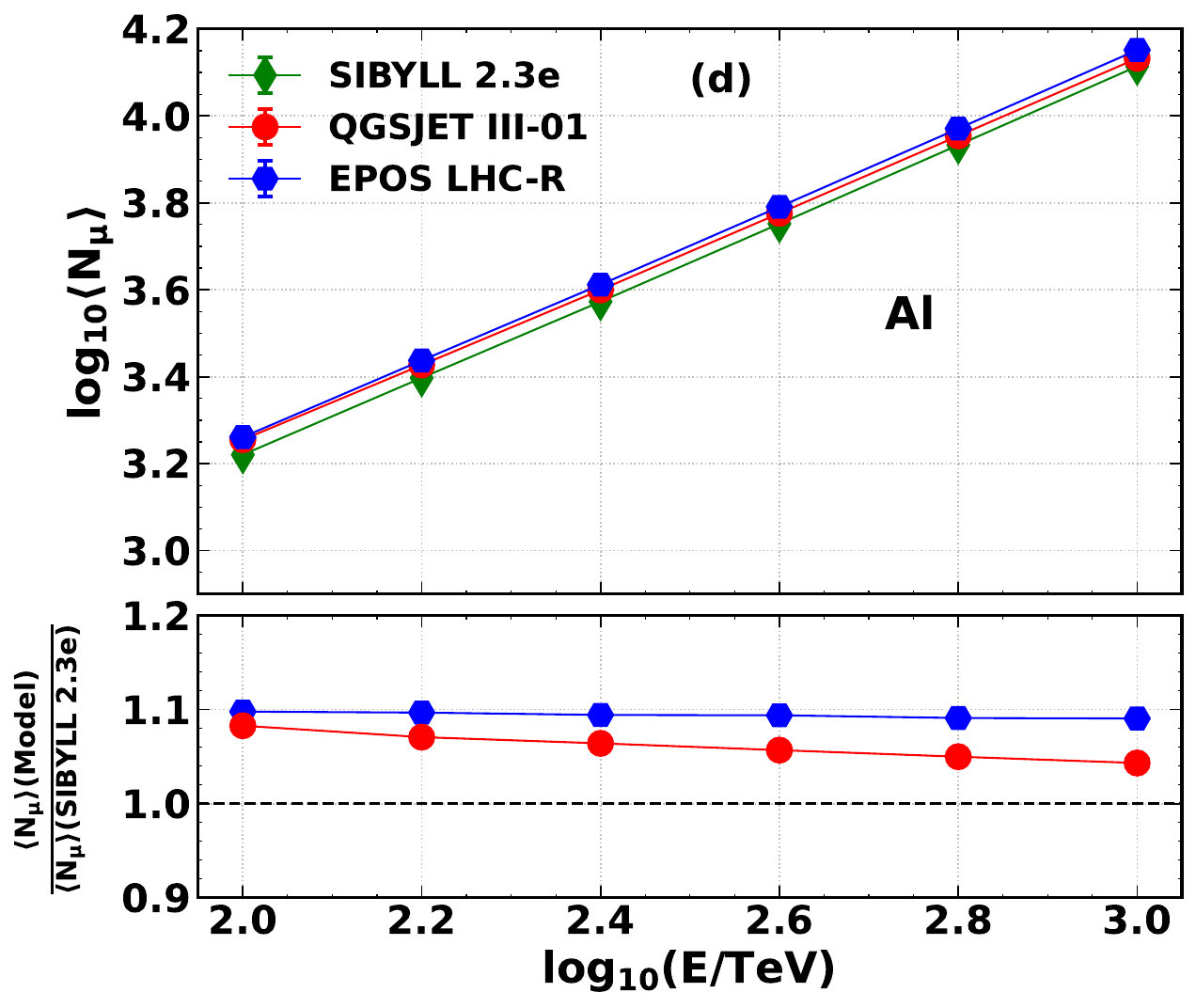}

\includegraphics[width=0.9\columnwidth]{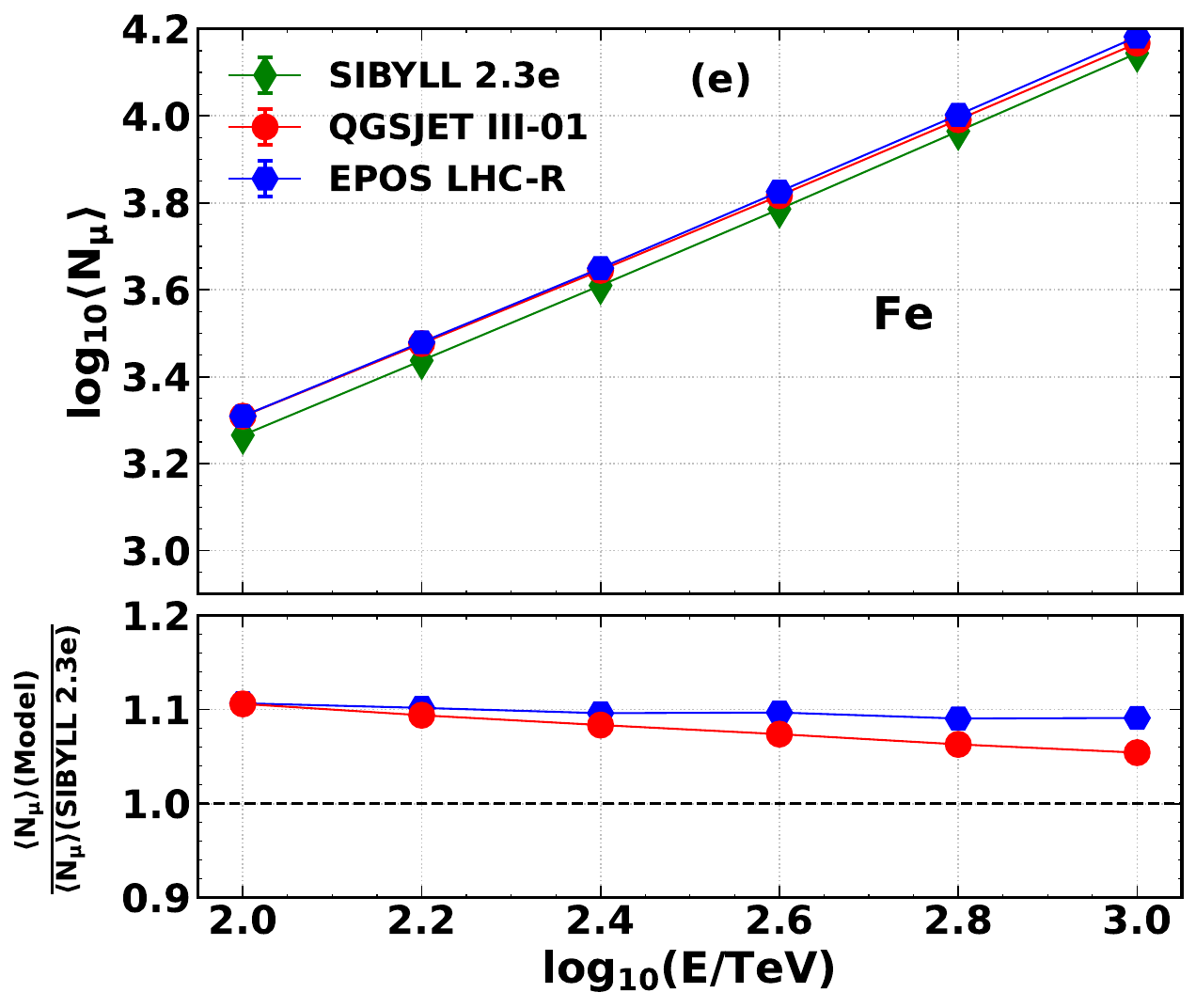}

\captionof{figure}{Top panel: log$_{10}~\langle N_\mu \rangle$ (for $E_\mu \geq 1$~GeV) as a function of primary energy for H-(a), He-(b), N-(c), Al-(d) and Fe-(e) simulated with QGSJET III-01, EPOS LHC-R, and SIBYLL~2.3e. Bottom panel: Ratio of $\langle N_\mu \rangle$of EPOS LHC-R and QGSJET III-01 w.r.t. SIBYLL~2.3e.}
\label{fig:monoE_percdiff}

\vspace{0.5cm}

Considering the improved muon production and technical developments of the latest hadronic interaction models, only QGSJET III-01, SIBYLL 2.3e and EPOS LHC-R are considered in the analyses presented hereafter. These models are used for evaluating model-dependent variations in muon multiplicity using mono-energetic showers as well as for comparisons with GRAPES-3 measurements.

The differences in the $N_\mu$ predictions among the hadronic interaction models are examined using mono-energetic EAS Dataset II mentioned Section  \ref{mono-E-dataset}. Fig.~\ref{fig:monoE_percdiff} shows $\log_{10}\langle N_\mu \rangle$ as a function of the  primary energy for the H, He, N, Al, and Fe primaries, simulated with QGSJET III-01, SIBYLL~2.3e and EPOS LHC-R. The lower panels show the ratio of  $\langle N_\mu \rangle$ of QGSJET III-01 and EPOS LHC-R  to SIBYLL~2.3e. Statistical uncertainties are smaller than the marker size. EPOS LHC-R predicts the highest $N_\mu$ for all primaries and energies, exceeding SIBYLL~2.3e by $8$ -- $11\%$. This excess remains nearly constant across the energy range, with variations of less than 1.5\%. QGSJET III-01 also predicts higher $N_\mu$ than SIBYLL~2.3e, with differences between $-1\%$ and $11\%$. The QGSJET III-01 difference decreases with energy for all primaries and increases with primary mass: it ranges from $3\%$ to $-1\%$ for H and from $11\%$ to $5\%$ for Fe. The EPOS LHC-R -- QGSJET III-01 gap narrows with increasing mass, and the two models agree for Fe at 100~TeV.

\subsection{Validation of hadronic interaction models with GRAPES-3 data}
\label{compare_datamc}

For this analysis, the Global Spline Fit (GSF) model is adopted for the parameterization of the primary CR energy spectra and mass composition. The GSF framework provides a data-driven description of CR flux over a wide energy range by combining both direct and indirect experimental measurements \cite{Dembinski:2017zsh}. In the GSF model, CR flux is classified into four mass groups, proton (H*), helium (He*), oxygen  (O*), and iron (Fe*),  with approximately equal spacing in logarithmic mass ($ln~A$). Each mass group is represented by a leading element (indicated with a star), whose rigidity (R) dependent differential flux $J_L(R)$ is parameterized using cubic B-splines given as 

\begin{equation}
J_L(R)
=
 \sum_k a_{Lk}\ \times 
b_k{(\ln(R/\mathrm{GV}))} \times
\left(\frac{R}{\mathrm{GV}}\right)^{-3}
\end{equation}

where $a_{Lk}$ are the free parameters (spline amplitudes) determined from the fit to CR data, $b_k{(\ln(R/\mathrm{GV}))}$ are the cubic B-spline functions. The factor $(R/GV)^{-3}$ is introduced to improve the numerical stability of the fit \cite{Fujisue:2025wnp}. Based on this parameterization, the GSF differential fluxes for components H*, He*, O* and Fe* were obtained using the parameters given in ~\cite{Fedynitch:2026ugq} and used in the event reweighting procedure.

The simulated  EASs were generated with a differential energy spectrum proportional to $E^{-1}$ over the energy range of $10^{4}$--$10^{6}$~GeV and $10^{6}$--$10^{7}$~GeV,  providing  uniform statistics in energy bins. For each simulated event, the spectral weight is calculated as

\begin{equation}
w(E)=\frac{\Phi_{\rm GSF}(E)}{\Phi_{\rm gen}(E)},
\label{eq:weight}
\end{equation}

where $\Phi_{\rm GSF}(E)$ is the differential flux predicted by the GSF model and $\Phi_{\rm gen}(E)$ is the effective differential flux represented by the MC sample. The effective MC simulation flux is obtained from the normalized probability density of generation $E^{-1}$ by normalizing it to the total number of simulated  EASs and the geometric acceptance of the simulation. The weights generated are used to reshift the $E^{-1}$ spectrum to elemental spectra provided by GSF composition model for each of the primaries.

Since the GSF model is parameterized in four mass groups whereas the simulations were performed for five representative primaries, the H* and He* group fluxes were directly assigned to the corresponding simulated samples of H and He. The O* group flux is used to represent the N component, while the Fe* group flux is divided between the aluminum and iron samples, assuming a fixed Al/Fe ratio of 0.8 \cite{Tanaka_2012}. The resulting weights were applied to every simulated event without rejecting any showers. Then the simulated events from all five primaries (H, He, N, Al, and Fe) were combined into a single dataset representing the physical flux according to GSF composition model for comparison with GRAPES-3 measurements.

\begin{figure}[h!]
    \centering
    \includegraphics[width=\linewidth]{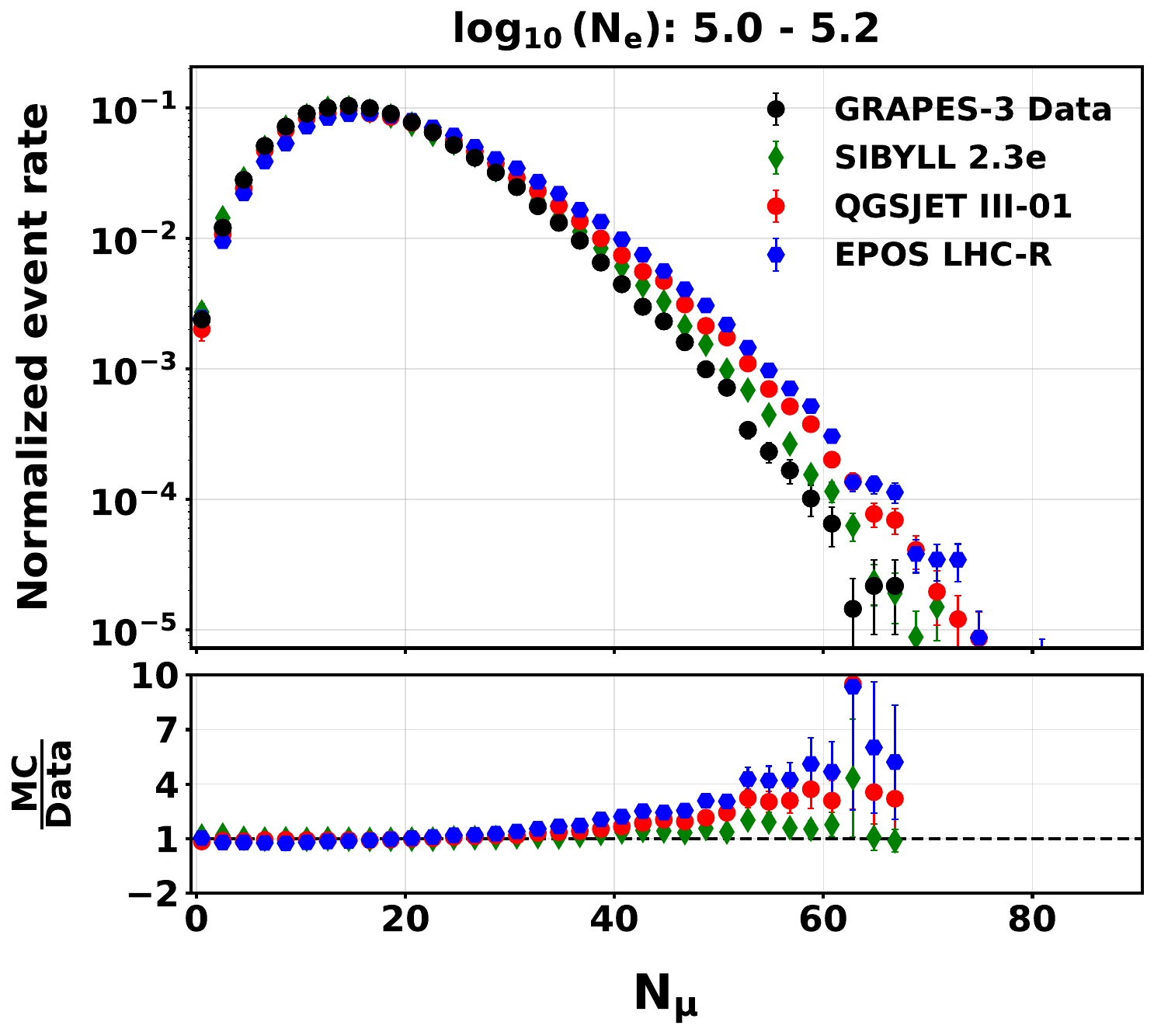}
    \caption{Comparison of Normalized MMDs predicted by data and MC simulations  combined according to GSF composition model for log$_{10}(N_e)$ bin 5.0 - 5.2. The lower panel shows the ratio of the normalized event rate in MC simulations to that in data.} 
    \label{mmd_datavsmc}
\end{figure}

For this analysis, the experimental dataset of year 2014 described in Section ~\ref{dataset_grapes3}, corresponding to a livetime of 300 days, is compared with the simulated dataset described in Section~\ref{powelaw_showers}. A common set of selection criteria is applied to both datasets, as described in Section~\ref{dataset_grapes3}. Both experimental and simulated data were considered in the shower size range $10^{4.4} \leq N_e \leq 10^{6.0}$, divided into logarithmically spaced bin widths of 0.2. The MMDs of the GRAPES-3 data were compared with the predictions of the model for each $\log_{10}(N_e)$ bin. Fig.~\ref{mmd_datavsmc} shows the comparison of MMDs for the $\log_{10}(N_e)=5.0$--$5.2$ bin, with the simulated data weighted according to the GSF composition model. The GRAPES-3 data and the model predictions exhibit a similar MMD shape. Although SIBYLL 2.3e  gives the closest agreement with the data, QGSJET III-01 provides a moderate agreement, and the EPOS LHC-R model shows the largest disagreement with the overprediction of $N_\mu$.

\begin{figure}[h!]
    \centering
    \includegraphics[width=\linewidth]{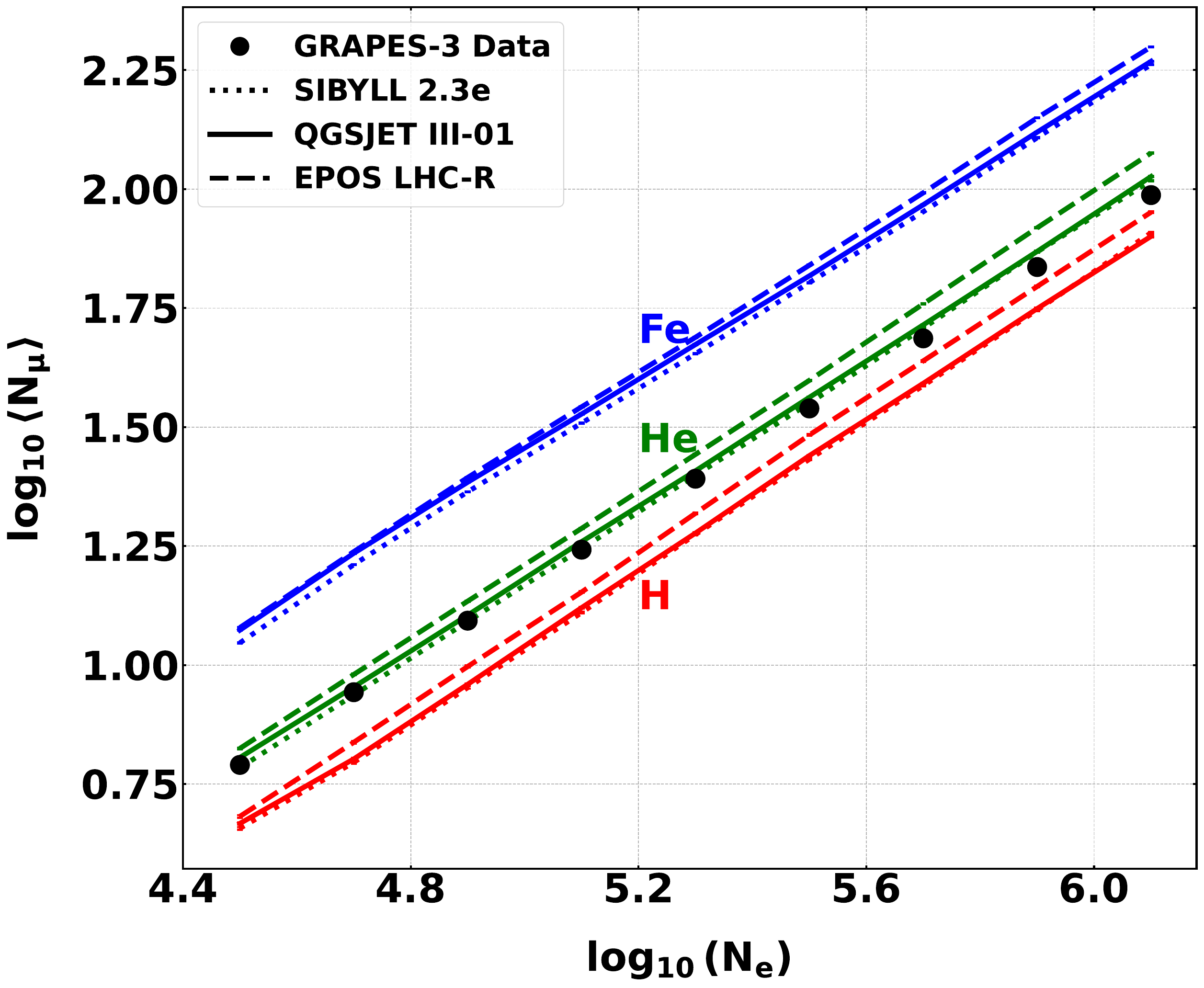}
   \caption{log$_{10}\langle N_\mu\rangle$ plotted as a function of  log$_{10}(N_e)$ with MC simulation predictions for proton (blue), helium (green) and iron (red) primaries weighted according to the  spectral profile provided by the GSF composition model.}
    \label{datavsmc_p_Fe}
\end{figure}

\begin{figure}[h!]
    \centering
    \includegraphics[width=\linewidth]{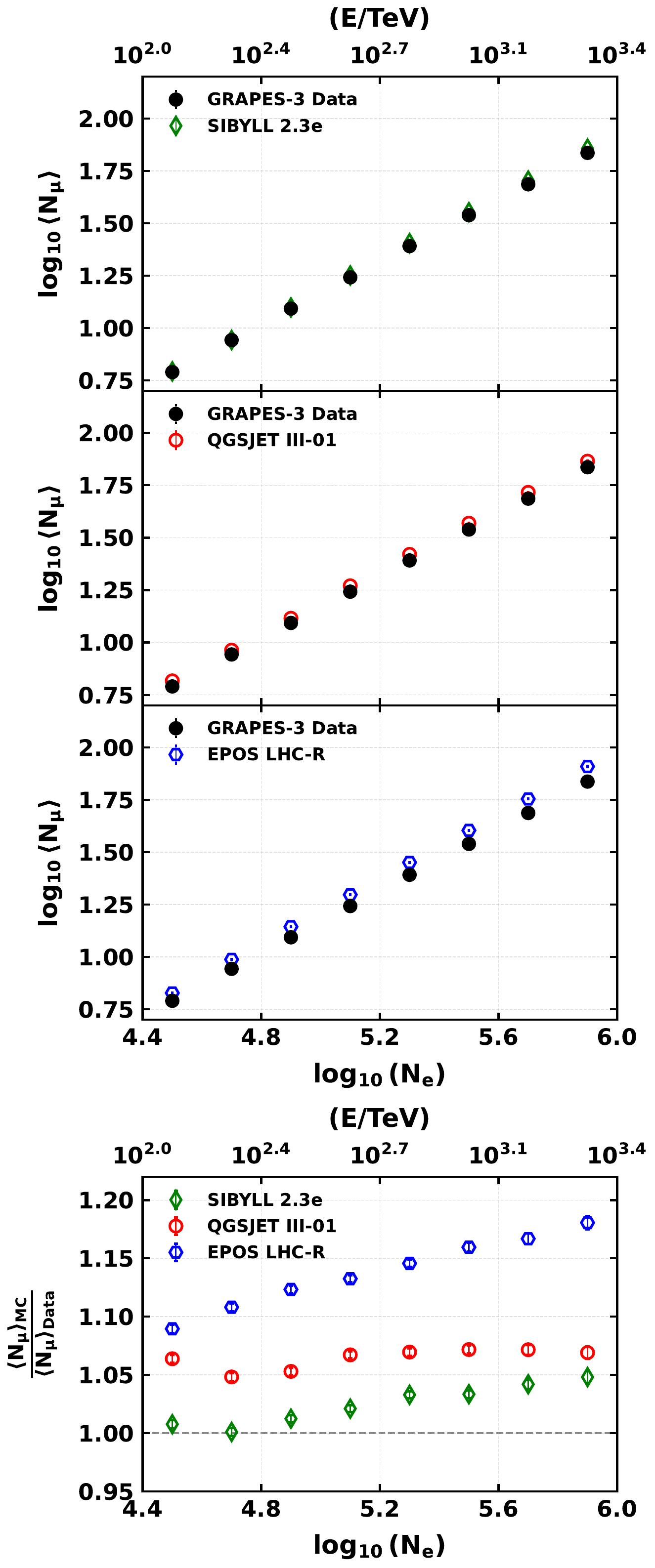}
   \caption{Top : $\log_{10}\langle N_\mu \rangle$ as a function of $\log_{10}(N_e)$ for  experimental data and the GSF  composition model, given for different hadronic interaction models  SIBYLL 2.3e, QGSJET III-01 and  EPOS LHC-R. Bottom: Ratio of $N_\mu$  predicted by different models to the experimental data.}

\label{data_vs_MC_models}
\end{figure}

Fig.~\ref{datavsmc_p_Fe} represents the comparison between GRAPES-3 data and the MC simulation predictions of $ \log_{10}\langle N_\mu \rangle$ as a function of $\log_{10}(N_e)$. The black solid markers represent the GRAPES-3 data, while the colored lines correspond to MC simulation predictions for H (red), He (green) and Fe (blue) primaries weighted according to the GSF composition model with different hadronic interaction models. The H and Fe primaries are shown as representative light and heavy components, respectively. The experimental data lie between the proton and iron predictions throughout the $\log_{10}(N_e)$ range and remain consistently closer to the helium predictions. The separation between proton and iron predictions reflects the sensitivity of the muon content to the primary mass, with iron-induced showers producing a significantly higher $N_\mu$ compared to proton showers at the same $N_e$. While Fig. \ref{datavsmc_p_Fe} illustrates the comparison of $N_\mu$ of data with light and heavy primaries, the comparison of data with predictions based on combined PCR composition with the GSF model is shown in Fig. ~\ref{data_vs_MC_models}.

Fig. ~\ref{data_vs_MC_models} compares the $\langle N_\mu\rangle$ measured by GRAPES-3 with the predictions of the hadronic interaction models SIBYLL 2.3e, QGSJET III-01, and EPOS LHC-R using the GSF composition model. The upper three panels show $\log_{10}\langle N_\mu\rangle$ as a function of $\log_{10}(N_e)$ for  SIBYLL 2.3e, QGSJET III-01, and EPOS LHC-R, from top to bottom, respectively. The all-particle primary energy (in TeV) corresponding to $\log_{10}(N_e)$ is given in the upper x-axis. This energy is calibrated using the energy–shower size relation (see the supplemental material of Ref. \cite{FahimPRL}) and represents the median energy of all primary particles combined according to the GSF model using QGSJET III-01.

All three models reproduce the general increase in the average muon content with shower size. However, the predicted muon content is systematically higher than that observed in the data over the entire range of $\log_{10}(N_e)$. Among the models considered, SIBYLL 2.3e and QGSJET III-01  provide the closest agreement with the GRAPES-3 data, while EPOS LHC-R predicts the largest muon excess.

The lower panel shows the ratio of $\langle N_\mu \rangle$ predicted by the hadronic interaction models to the experimental data. The deviations are positive over the entire range of $\log_{10}(N_e)$, indicating that all three models systematically predict a higher muon content than that observed in the measurements. The magnitude of the deviation varies between the models, with SIBYLL 2.3e   predictions remaining within $5\%$ of the experimental data and QGSJET III-01 showing deviations within $7\%$. These relatively small deviations indicate better agreement with the measured mean muon multiplicity. In contrast, EPOS exhibits a larger excess of $9$–$18\%$, indicating a substantial overestimation of muon content. This difference suggests that the predicted muon multiplicity is sensitive to the choice of hadronic interaction model, with EPOS showing a more pronounced discrepancy with the GRAPES-3 measurements than  SIBYLL and QGSJET.

\section{Summary}
\label{summary}

 In this work, we investigated the performance of the latest hadronic interaction models implemented in CORSIKA v:7.8010 through a detailed study of muon multiplicity. The analysis was carried out in two stages. First, we compared the latest models with their predecessor versions and evaluated the intrinsic differences among the latest models using mono-energetic vertical EASs.  For this comparisons only muons with energy $E_\mu \geq 1$ GeV were considered at the GRAPES-3 observation level (2.2 km altitude), corresponding to the G3MT energy threshold for vertically incident muons. Secondly, we compared the predictions of the hadronic interaction model with the muon multiplicity measurements from the GRAPES-3 experiment over several $N_e$ intervals, which were used as a proxy for the primary energy. The EAS events of H, He, N, Al, and Fe, generated with a spectral index of $-1$, are weighted according to the GSF composition model and used for this comparison. 

Comparison of the latest hadronic interaction models with mono-energetic showers for QGSJET III-01, SIBYLL 2.3e, and EPOS LHC-R, with their predecessor versions, QGSJET II-04, SIBYLL 2.3d, and EPOS LHC, shows that QGSJET III-01 and EPOS LHC-R predict systematically higher muon multiplicities by approximately 5\% and 10\%, respectively at 100 TeV. In contrast, the predictions of SIBYLL 2.3e differ from those of SIBYLL 2.3d by less than 3\%.  A comparison among the latest hadronic interaction models shows a clear hierarchy in predicted muon multiplicity, with EPOS LHC-R consistently predicting the highest $N_\mu$, followed by QGSJET III-01, while SIBYLL 2.3e generally predicts the lowest. Compared to SIBYLL 2.3e, EPOS LHC-R predicts $8$--$11\%$ higher muon multiplicities across all primaries and energies. QGSJET III-01 also predicts muon multiplicities higher than those of SIBYLL 2.3e, with differences ranging from $-1\%$ to $11\%$. The QGSJET III-01--SIBYLL 2.3e difference decreases with increasing energy for all primaries and increases with primary mass, ranging from $3\%$ to $-1\%$ for protons and from $11\%$ to $5\%$ for iron. The difference between EPOS LHC-R and QGSJET III-01 decreases with increasing primary mass, with the two models predicting similar muon multiplicities for iron at 100~TeV.

 GRAPES-3 data collected in 2014, corresponding to a live time of 300 days, were used to compare the mean muon multiplicity predicted by the latest hadronic interaction models with experimental measurements. All three models reproduce the general trend of increasing the mean multiplicity of muons with shower size, although they systematically overpredict the measured values. SIBYLL 2.3e and QGSJET III-01 show a closer agreement with the GRAPES-3 data, with deviations within $5\%$ and $7\%$, respectively. In contrast, EPOS LHC-R predicts a substantially higher muon content, with deviations of approximately $9$--$18\%$. These results demonstrate that the predicted mean muon multiplicity depends on the choice of hadronic interaction model, with SIBYLL 2.3e  and  QGSJET III-01 providing a closer description of the GRAPES-3 measurements than EPOS LHC-R.

The comparison of MC simulation predictions with GRAPES-3 data constrains muon production in current hadronic interaction models over the energy range studied. SIBYLL 2.3e and QGSJET III-01 show better agreement with the measured mean muon multiplicity than EPOS LHC-R, indicating that the choice of hadronic interaction model can affect the interpretation of muon-sensitive air shower observables.

\section*{Acknowledgements}
The authors thank A. Anandaraj, S. Kingston, K. Manjunath, S. Murugapandian, S. Pandurangan, B.Rajesh, V. Santhoshkumar, M.S. Shareef, C. Shobana and R. Sureshkumar for their efforts in the operation and maintenance of the GRAPES-3 experiment.  We acknowledge the support of the Department of Atomic Energy, Government of India, under Project Identification No. RTI4002. C. R. Raveena, acknowledges the support received from the Department of Science and Technology (DST), Government of India, under the INSPIRE Fellowship Scheme (Code No. IF220284) and Amity University Uttar Pradesh, Noida, for providing the necessary research infrastructure.

 \bibliography{bibitem}

\end{document}